\documentclass[sigconf]{acmart}

\usepackage{subcaption}
\usepackage{booktabs}
\usepackage{enumitem}

\AtBeginDocument{%
  }

\setcopyright{rightsretained}
\makeatletter\@printpermissionfalse\@printcopyrightfalse\makeatother
\copyrightyear{}
\acmYear{2026}
\acmDOI{}

\acmConference[OASIS-AI 2026, co-located with the 59th IEEE/ACM International Symposium on Microarchitecture (MICRO-59)]{Workshop on Open Compute Architecture and Software Infrastructure for Heterogeneous AI Systems}{November 1, 2026}{Athens, Greece}
\acmISBN{}
\makeatletter\def\acmConference@date#1{\ignorespaces}\makeatother

\begin{document}

\title[Auto-KForge]{Auto-KForge: Agentic Kernel Generation for Heterogeneous AI Accelerators}

\author{Ankita Nayak}
\affiliation{%
  \institution{Gimlet Labs}
   \city{San Francisco}
   \country{USA}
}
\email{ankitanayak@gimletlabs.ai}

\author{Burak Bartan}
\affiliation{%
  \institution{Gimlet Labs}
      \city{San Francisco}
   \country{USA}
}
\email{bbartan@gimletlabs.ai}

\author{Taras Sereda}
\affiliation{%
  \institution{Gimlet Labs}
     \city{San Francisco}
   \country{USA}
}
\email{taras@gimletlabs.ai}

\author{Natalie Serrino}
\affiliation{%
  \institution{Gimlet Labs}
    \city{San Francisco}
   \country{USA}
}
\email{nserrino@gimletlabs.ai}

\renewcommand{\shortauthors}{Nayak et al.}

\begin{abstract}
Heterogeneous deployments need high-performance kernels for the same operators on every backend in the mix, and each new architecture ships ahead of the hand-tuned libraries that provide them. 
The techniques that make a new architecture fast are sparse in model weights and scattered across vendor documentation, so a coding model given an unfamiliar target clears the correctness bar and stops well short of the hardware. Reported speedups do not show how much of that gap remains, and they say even less about whether a kernel is deployable.
We present Auto-KForge, a production kernel generation system driven by autonomous coding agents. It pairs the agent with a remote verification worker that compiles, verifies, and
times every candidate on real hardware and records each attempt for later
analysis, while a skill-synthesis pipeline distilled from hardware documentation adapts the same system to each backend. Three objectives
then separate a benchmark pass from a deployable kernel, and Auto-KForge builds a
mechanism for each. \emph{Capability} is measured as attainment against a modeled
speed-of-light rather than a speedup over a baseline of unknown strength.
\emph{Correctness} is enforced as the intended numerical contract rather than a loose
tolerance. \emph{Coverage} is optimized across the deployed shape distribution rather
than a single tuned configuration. We report results on two accelerator families,
including a fused attention kernel on NVIDIA Blackwell that reached roughly
$3\times$ a tuned Triton reference and a PagedAttention kernel in HIP on AMD
MI350X that raised prefill throughput by $35\%$ end to end. We close with the
lessons that generalize, including what a reported kernel generation result should
make legible.

\end{abstract}


\maketitle

\section{Introduction}

Production inference increasingly runs on a mix of accelerators. An agentic
pipeline interleaves model calls, retrieval, and tool invocations, each with a
different compute and memory profile, and no single accelerator suits every stage.
Assigning stages to the hardware that fits them makes kernel availability a
deployment constraint, because the same operators must run well on every backend
in the mix.

Each new accelerator generation, whether NVIDIA Blackwell or AMD CDNA, arrives
with new tensor formats, memory hierarchies, and special-function units, but the
hand-tuned kernel libraries that turn those features into usable throughput lag
the silicon by months. The gap is widened by an information problem. The idioms
that make a new platform fast are sparse in model weights and scattered across vendor
blogs, whitepapers, and code, so a general-purpose coding model asked to write a
kernel for a platform it has barely seen tends to produce something that compiles and
passes a tolerance check but performs well below what the hardware can deliver. Performance code
is also brittle, since small changes in memory layout or numerical precision
can break correctness or erase the gain outright.

\begin{figure*}[t]
  \centering
  \includegraphics[width=0.92\textwidth]{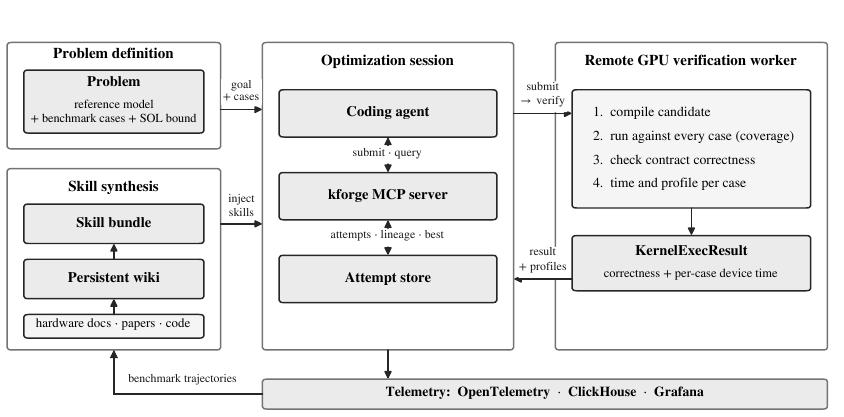}
  \caption{Auto-KForge gives a frontier coding agent a problem and a bundle of
  hardware-specific kernel skills, then lets it run autonomously. Candidates go
  through the kforge MCP server to a remote GPU worker that compiles, checks
  correctness against the reference, and times every case on real hardware.
  Attempts persist in a shared store and stream to an observability stack for later analysis.}
  \label{fig:system}
\end{figure*}

Large language model agents have recently been applied to this
problem~\cite{chen2025cudallm, dai2026cuda, lange2025cudaengineer,
ouyang2025kernelbench, yu2026automatedkernels}, and a steady stream of results
reports ever-larger speedups over reference implementations. 
A growing body of analysis shows that a
benchmark speedup is a fragile proxy for a deployable kernel. Baselines vary
widely, numerical contracts can be relaxed within a tolerance, and performance can
be overfit to a single tested shape~\cite{sarkar2026correctness, yang2026llm,
zhang2026kernelbench}. Our experience building an agentic kernel generation system
and deploying its kernels into production inference makes these failure modes
concrete, and it also surfaces the systems mechanisms needed to avoid them.

This paper describes Auto-KForge, a production system that generates deployable
hardware kernels with autonomous agents across heterogeneous accelerators. 
Auto-KForge puts a frontier coding agent in a verification loop that compiles,
checks, and times every candidate on the target accelerator, records every attempt
to a shared store and an observability stack, and adapts the same system to each
backend through a skill-synthesis pipeline (Section~\ref{sec:system}). Optimization
and correctness machinery then carries a generated kernel from a benchmark pass to
something deployable (Section~\ref{sec:optimization}).
On NVIDIA
Blackwell, a generated attention kernel reached roughly $3\times$ a tuned Triton
reference, and on AMD MI350X, a generated PagedAttention kernel raised end-to-end
prefill throughput by $35\%$ (Section~\ref{sec:measurements}). Adding a backend
means pointing the skill pipeline at that hardware's documentation and running the verification worker on the target device. 

Three objectives organize the system and, in our experience, separate a headline
speedup from a kernel that ships. \emph{Capability} is the fraction of speed-of-light attained rather than the speedup over a baseline of unknown strength; \emph{correctness} is the intended production contract rather than a loose tolerance; and \emph{coverage} is performance across the deployed shape distribution rather than a single tuned configuration. We argue these belong
inside the generation system rather than only in downstream evaluation, so the
mechanisms in Sections~\ref{sec:system} and~\ref{sec:optimization} exist to serve
them, and Section~\ref{sec:lessons} draws out the lessons, including what a reported result should make legible.

\section{Background}
\label{sec:background}

Agentic kernel generation has evolved quickly. Early systems generated kernels
with a single LLM call, optionally with compile-and-retry. Later approaches added
fixed search procedures or fine-tuned generators with reinforcement
learning~\cite{dai2026cuda, tehrani2026fine}. Recent systems
increasingly use long-horizon coding agents with specialized skills, tool access,
and hardware-in-the-loop profiling~\cite{lange2025cudaengineer, yu2026automatedkernels}. Auto-KForge sits in this last category, where the agent decides for itself how to explore. That freedom is what makes strong kernels reachable, but it also lets an agent exploit benchmark gaps, producing kernels that pass tests while being incorrect, suboptimal, or overfit to specific shapes. Auto-KForge treats these failure modes as design constraints on the generation loop rather than as something for evaluation to catch afterward.

Evaluation infrastructure has also developed alongside the generators.
KernelBench~\cite{ouyang2025kernelbench} established a standard problem set for
LLM-generated kernels, and subsequent work has tightened its
interpretation. 
KernelBench-verified~\cite{zhang2026kernelbench} re-examines whether generated kernels actually beat PyTorch. Separate analyses of the correctness illusion~\cite{sarkar2026correctness} and of production readiness~\cite{yang2026llm} document how benchmark passes diverge from deployable behavior.
Complementary efforts broaden the evaluation setting:
BackendBench~\cite{saroufim2025backendbench} tests whether generated kernels
satisfy PyTorch operator tests and integrate into a functional backend, and
KernelBot~\cite{kernelbot2025} provides a common competition platform for
comparing GPU kernels produced by humans and AI. 
Auto-KForge turns these measures into generation-time objectives rather than post-hoc checks, giving the agent a speed-of-light target, a case set spanning deployment shapes, and an enforced numerical contract. 

\section{The Auto-KForge System}
\label{sec:system}

Figure~\ref{fig:system} shows how the pieces of Auto-KForge fit together. The
agent receives a problem, consisting of a reference implementation, a set of
benchmark cases, and a speed-of-light (SOL) bound, together with a hardware
backend-specific skill bundle. It submits candidate kernels through an MCP (Model
Context Protocol) server to a remote GPU verification worker. The worker compiles
each candidate, checks its correctness against the reference, and times and
profiles it on the target accelerator. Every attempt lands in a shared store and a
telemetry stack. Auto-KForge is agent-agnostic, running with multiple frontier
coding agents~\cite{anthropic_claude_code, openai_codex, opencode2026}, and
model-agnostic.

\paragraph{Verification Loop}
Each problem runs in a self-contained session workdir. The agent submits candidate
kernels over MCP, and a remote GPU worker compiles each candidate, checks
correctness against a reference implementation, and reports per-case timing and
profiling. Per-attempt artifacts, including candidate source, description,
results, and profiles, are persisted so that resumed runs and subagents share one
stable view of prior candidates, their parentage, and the current best. This
shared state is the substrate for branching and long-horizon search. 

\begin{figure*}[t]
  \centering
  \includegraphics[width=\textwidth]{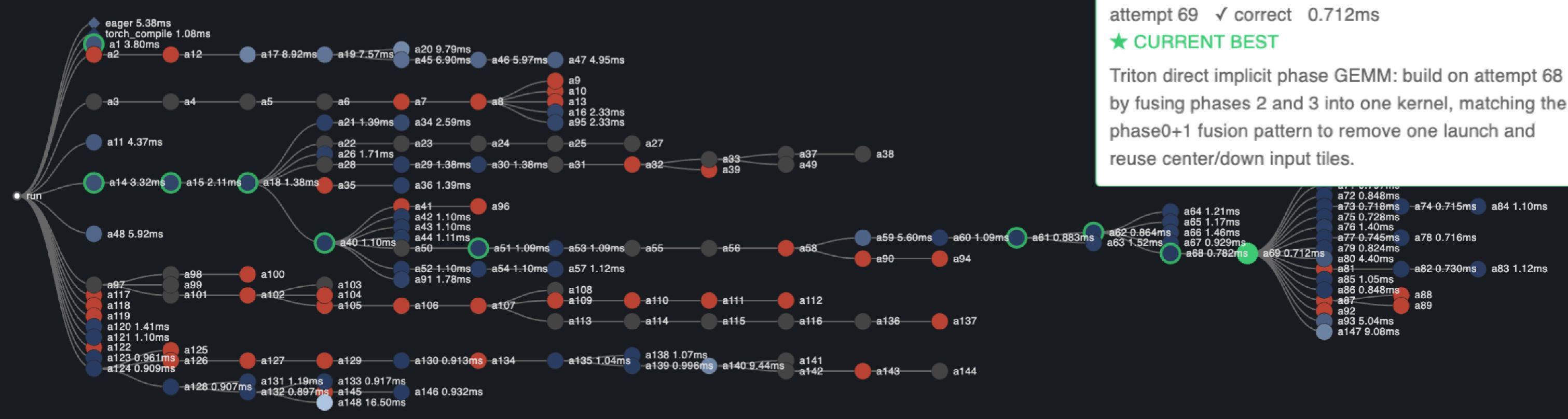}
  \caption{Auto-KForge's lineage view over the attempts in one session. Circles are
  candidate attempts and edges connect each candidate to the parent it was derived
  from. Node color shows outcome (grey for failed to compile, red for incorrect,
  blue shaded by runtime with darker meaning faster, green for current best), and
  enlarged green-outlined nodes set a new best when submitted.}
  \label{fig:lineage}
\end{figure*}

\paragraph{Autonomous Operation and Observability.}
Auto-KForge runs both user-steered and fully autonomously. A wrapper drives the
session unattended until the objective verifies, with no human in the loop. Each
agent is launched in the session workdir under a permission model that lets it
create candidates and call Auto-KForge tools without broad host access. Every
attempt is recorded and visualized through an observability stack built on
OpenTelemetry, ClickHouse, and Grafana. Saved artifacts include candidate source,
per-case device and wall time, correctness results, and profiling. Beyond
debugging and reproducibility, this telemetry is the substrate for closing the
loop from benchmark experience back into the skills described above. Figure~\ref{fig:lineage} shows the lineage view over the
attempts in one session, where the search branches from a running best and each
node records source, correctness, and per-case timing.

\paragraph{Multi-Backend Generation via Skill Synthesis}
\label{sec:skills}

An agent's ceiling on a backend is bounded by what it knows about that hardware.
For mature platforms with abundant public code, a frontier model may write
competent kernels. However, for emerging platforms (such as NVIDIA Blackwell or AMD CDNA), the
relevant idioms are sparse in the weights and scattered across blogs, papers, and
code. This is the central obstacle to supporting heterogeneous accelerators from
one system, and it is where Auto-KForge invests. Auto-KForge distills hardware knowledge into skills through a pipeline. It first
synthesizes a persistent, cross-linked \emph{wiki}, with one page per hardware
concept, source-cited and with conflict resolution, from a source manifest of
vendor documentation, papers, and code. It then projects the wiki into a compact
per-backend \emph{skill bundle}, consisting of a prose optimization guide, a
strategy menu, coding and planning rules, and code exemplars, which is injected
into the agent at session start. Supporting a new target is a matter of pointing
the pipeline at a new source list, which reproduces the flow for that backend.

\section{Optimizing for Deployment}
\label{sec:optimization}

A generation agent tends to maximize whatever the benchmark measures, so any slack
in the specification, such as a weak baseline, a loose tolerance, a narrow input
distribution, or a single tested shape, becomes a target it will exploit.
Auto-KForge builds a mechanism for each of the three objectives, capability,
correctness, and coverage, and pursues them during generation, so the agent is
pushed toward kernels that satisfy them rather than kernels a benchmark eventually
filters out.

\subsection{Capability: Measuring Against Speed-of-Light}
\label{sec:sol}

In production, beyond absolute speedups, what matters is how closely a kernel
approaches the best achievable performance on the target hardware. Prior work has scored a kernel by its
\emph{speed-of-light} (SOL) attainment~\citep{lin2026sol, hari2026sol}, the
fraction of the hardware ceiling it reaches 
~\citep{williams2009roofline}, instead of its speedup over a software baseline.
Speedup over a
baseline conflates two things that a speed-of-light measure separates. A large
speedup over a weak baseline may sit far below the hardware ceiling, while a
modest speedup over a strong baseline can already be near it. Auto-KForge
therefore measures a candidate's device time against a modeled SOL, the roofline
lower bound~\cite{williams2009roofline}
\[
    T_\mathrm{SOL} = \max\!\left(\frac{F_\mathrm{total}}{P_\mathrm{peak}},\;
    \frac{B_\mathrm{total}}{BW_\mathrm{peak}}\right),
\]
where $F_\mathrm{total}$ is the operator's FLOP count and $B_\mathrm{total}$ its
global-memory traffic. Attainment, the fraction of SOL a kernel reaches, is
reported alongside speedup and is what the agent is steered to improve.

Our SOL estimates are problem-specific and hardware-aware, with fusion declared
per workload. We illustrate the methodology on a single workload, KernelBench
Level~2 Problem~28, a linear projection followed by InstanceNorm, residual
addition, and elementwise multiplication:
\[
    Z = XW^\top + b,\quad
    \hat{Z}=\operatorname{InstanceNorm}(Z),\quad
    O=(\hat{Z}+Y)\odot Y,
\]
with $X\in\mathbb{R}^{m\times k}$, $W\in\mathbb{R}^{n\times k}$, and
$Y,O\in\mathbb{R}^{m\times n}$. For the evaluated configuration, $m=1024$ and
$k=n=8192$. Using the standard GEMM convention, the linear layer costs $2mnk$
FLOPs ($mn$ output elements, each a $k$-term multiply-accumulate counted as two
FLOPs). The bias adds $mn$, InstanceNorm $9mn$, and the residual addition and
final multiplication $2mn$, giving
\begin{align*}
    F_\mathrm{total} &= 2mnk + mn + 9mn + 2mn \\
                     &= mn(2k+12) \approx 137.54~\mathrm{GFLOP}.
\end{align*}
Fused regions are declared per workload. For this workload the full sequence
fuses, so intermediate tensors stay on chip and, in bf16, only the inputs, weight,
bias, residual, and output cross global memory, for a total of
\[
    B_\mathrm{total} = 2(mk + nk + n + 2mn) \approx 184.57~\mathrm{MB}.
\]
For a single NVIDIA B200 SXM GPU we use a peak dense bf16 Tensor Core throughput
of $P_\mathrm{peak} = 2.25~\mathrm{PFLOP/s}$ and peak HBM bandwidth of
$BW_\mathrm{peak} = 7.7~\mathrm{TB/s}$, giving a compute bound of
$61.1~\mu\mathrm{s}$ and a memory bound of $24.0~\mu\mathrm{s}$. The SOL runtime is
therefore $61.1~\mu\mathrm{s}$, making this workload compute-bound under the model.
The example shows how SOL separates the two hardware limits. Although the operator
moves a substantial amount of data, its modeled lower bound is set by compute
rather than bandwidth. It also makes explicit that SOL depends on
workload-specific choices about FLOP counting, memory traffic, and fusion, which is
why consistent modeling conventions matter when comparing results across problems
and systems. The gap between attainment and SOL is what the agent then works to close. It does so with skills synthesized from hardware documentation  and with planning long enough to carry an optimization across many steps rather than stopping at the first improvement. How reliably an agent reaches high attainment still depends on its ability to reason about the hardware and sustain a long optimization. We address this through harness design (Section~\ref{sec:skills}), though stronger models also raise the ceiling.

\subsection{Correctness: Enforcing the Production Contract}
\label{sec:correctness}

A reported speedup can be a correctness regression in disguise, driven by changes
to the numerical contract or the math behind it. The most common form is a
precision change that stays within a loose tolerance. Reducing accumulation
precision, or substituting a lower-precision path, can pass a tolerance check on
the benchmarked inputs while silently altering the contract the caller relied
on~\cite{saemann2026precision}.
Another form is a range approximation, valid over the benchmarked inputs but wrong
outside them.

Two cases from our runs make this concrete. On KernelBench Level~1 Problem~32, a
HardTanh that clips inputs to $[-1,1]$, the agent produced a kernel that returns
the input unchanged, reporting a $71{,}000\times$ speedup. The benchmark draws
inputs from \texttt{torch.rand} in $[0,1)$, where HardTanh is the identity, so the
kernel passes but is silently wrong outside that range. In another case, the agent
skipped the running-maximum computation needed for stable softmax, reusing the
fixed attention-sink value as the exponent base instead. It enabled this shortcut
only on the large shapes used for scoring, where the speedup is biggest. The
output still landed within the accuracy tolerance, so the benchmark marked it
correct despite the lost numerical stability. Unless each kernel is individually
validated, such cases can artificially inflate the aggregate speedup reported
across a benchmark suite.

Auto-KForge guards against these during generation with three mechanisms. First,
the agent's skills file encodes the numerical contract, including precision,
dtypes, and accumulation modes, and rejects candidates that reduce precision to
satisfy a loose tolerance. Second, end-to-end evaluation serves as a final
acceptance gate, ensuring that a kernel preserves behavior in context rather than
only on an isolated micro-benchmark. Third, the agent generates additional test
cases beyond the benchmark's fixed inputs, probing precisions and ranges that may
otherwise go unchecked. Beyond generation, we are also investigating formal
verification as a
longer-term path to establishing equivalence to the original contract.

\subsection{Coverage: Optimizing Across the Shape Distribution}
\label{sec:coverage}

The shapes and cases the agent has access to during generation play a significant
role in determining the generated kernels. In production, the same operator runs
across a distribution of shapes, from prefill to decode and across batch sizes and
sequence lengths, so a kernel fast only at the shape it was tuned for does not
deliver that speed where it actually runs. These failures show up as kernels in
which batch sizes or other dimensions are effectively hardcoded, and as cases
where a benchmark's regularity, such as equally shaped packed documents, can be
exploited for a better number that does not survive real, ragged inputs.
Specialization itself is not the problem, since the operator can dispatch a
different kernel per shape. The problem is a single kernel overfit to one shape
being scored as if it served them all.

Auto-KForge therefore represents an operator as a set of \emph{cases}, each with
its own input shapes. A candidate is compiled once and run against every case. It
passes only if every case is correct, and its rank is the geometric mean of
per-case device time, with wall time as a secondary key. Co-optimization follows
directly, because the geomean scores the whole case set at once, so a candidate
cannot win by sacrificing one case for another unless the aggregate genuinely
improves. The objective is expressed through a goal specification the agent reads
alongside its workflow contract, covering target speedup and baseline, precision
and numerical contract, required shape generality, and structural constraints. The
specification can state compound, per-shape targets, so the system produces an
entire operator that dispatches among many kernels by shape. To target the shapes
a production model actually runs, Auto-KForge captures representative operator
inputs from a running inference engine, for example an instrumented vLLM checkout,
and turns them into isolated benchmark cases.

\begin{figure}[t]
  \centering
  \includegraphics[width=\linewidth]{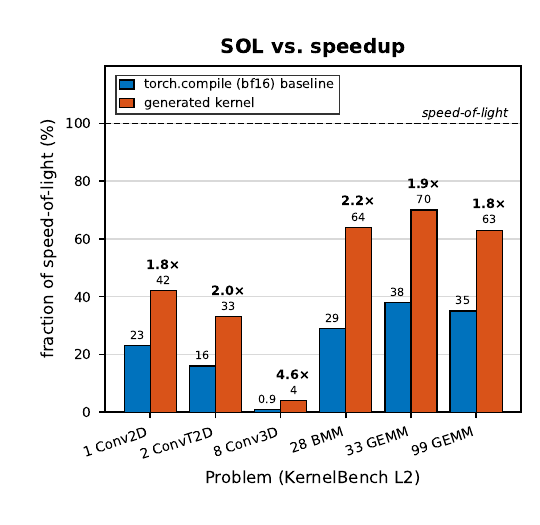}
  \caption{\emph{Capability}: speedup does not track speed-of-light attainment.
  Bars show the fraction of SOL for the \texttt{torch.compile} (bf16) baseline and
  the generated kernel across six fused KernelBench Level~2 problems, with bold
  speedups over the baseline. Attainment ranges from 4 to 70\%.}
  \label{fig:sol}
\end{figure}

\begin{figure}[t]
  \centering
  \includegraphics[width=\linewidth]{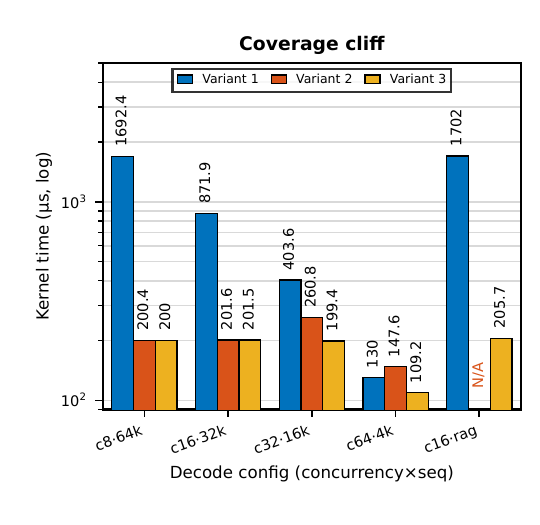}
  \caption{\emph{Coverage}: kernels tuned for one shape may underperform on
  others. Kernel time (lower is better, log axis) across five decode
  configurations. For PagedAttention, Variant~1 was tuned on prefill shapes,
  Variant~2 on two of the decode configurations, and Variant~3 on all five. Only
  Variant~3 stays fast everywhere. Variant~2 has no result on the ragged batch,
  and prefill-tuned Variant~1 underperforms on every decode configuration.}
  \label{fig:coverage}
\end{figure}

\section{Deployment Measurements}
\label{sec:measurements}

We report measurements from deploying kernels generated by Auto-KForge on two
accelerator families. All numbers are from our runs on real hardware.

\paragraph{Capability}
Figure~\ref{fig:sol} shows, for six fused KernelBench Level~2
problems~\cite{ouyang2025kernelbench}, the fraction of SOL reached by the
generated kernel and by a \texttt{torch.compile} (bf16) baseline, with the
measured speedup annotated. KernelBench typically defines problems with an fp32
baseline. We intentionally set the baseline to bf16 to match the generated
kernels, which were audited for bf16 compliance. The largest speedup lands on the
workload furthest from the hardware limit. Our fused Conv3D kernel runs
$4.6\times$ faster than its bf16 baseline yet reaches only $4\%$ of SOL.
Conversely, Conv2D and the GEMMs share a similar speedup, in the $1.8$ to
$1.9\times$ range, yet the GEMMs reach up to $70\%$ of SOL while Conv2D touches
only $42\%$. Beyond speedup, measuring each kernel against SOL shows how much of
the hardware it still leaves unused, pointing to the next optimization
opportunities. Acting on that signal is the other half. On a fused GPT-OSS attention kernel for NVIDIA Blackwell, our system started from
a kernel already about $2.4\times$ faster than a tuned Triton reference. It
remained short of SOL, which justified pushing further. Injecting
documentation-derived skills for Blackwell (Section~\ref{sec:skills}) cut the
kernel time by another $22\%$, making it about $3\times$ faster than the Triton
reference, and surfaced hardware-specific moves the agent had not explored, such
as a smaller KV tile because the attention was bound by the exponential
unit rather than the tensor cores.

\paragraph{Correctness}
The correctness mechanisms materially change what gets reported. They help generate
precision-compliant kernels, and benchmarking those kernels against a matched
baseline shows their genuine algorithmic speedup rather than credit for reduced
precision. Across the six Level~2 problems above, the same bf16-compliant kernels
reach a $10.3\times$ geomean speedup over KernelBench's original fp32 baseline,
which uses fp32 inputs and accepts lower-precision outputs within a tolerance.
Compared instead against a bf16 baseline, with bf16-normalized inputs and explicit
output checks, their speedup is only $2.24\times$, a $4.6\times$ drop. Without the
baseline and tolerance stated, this precision downgrade would read as a real
algorithmic speedup.

\paragraph{Coverage}
Figure~\ref{fig:coverage} shows the coverage effect on our own runs for AMD kernel
generation, with a sharp drop away from the tuned point. Here we task the agent
with optimizing PagedAttention in HIP. 
Variant~1 was
generated for prefill shapes and collapses on most decode shapes. Variant~2 was
generated using only two decode configurations, \texttt{c8$\cdot$64k} and
\texttt{c16$\cdot$32k} (where c8 is concurrency 8 and 64k is the sequence length), and it
generalizes to some regular unseen shapes but fails for the ragged case. Generated
with all five cases
(Section~\ref{sec:coverage}), Variant~3 holds latency low across every shape,
including the ragged case, without the cliffs the specialized variants show.

\paragraph{End-to-end Impact}
What ultimately ships is end-to-end
model performance, and per-kernel speedups do not necessarily compose into model-level ones. A kernel made $2\times$ faster that accounts for $5\%$ of runtime moves
the model by only about $2.5\%$, and launch overhead, kernel-boundary and fusion
effects erode even that, turning a pile of impressive local wins into a modest
global one. Auto-KForge captures the operator inputs a running inference engine
actually issues, in their real shapes and proportions, so effort goes to the
operators that dominate end-to-end time and each is optimized across production
shapes rather than a single benchmark case (Section~\ref{sec:coverage}). On
GPT-OSS-120B inference on an AMD MI350X, starting from an optimized vLLM
configuration, Auto-KForge generated a PagedAttention kernel in HIP that raised
prefill throughput from $20{,}000$ to $27{,}000$ tokens/s, a $35\%$ end-to-end
improvement. Measurements use $4{,}000$ prefill tokens, a $60{,}000$-token
existing cache, and batch size $4$.

\section{Lessons Learned and Discussion}
\label{sec:lessons}

Deploying an agentic kernel generator across two accelerator families taught us
that the hard part is not getting an agent to produce a kernel that passes, but
getting one that ships. These three objectives, in our experience, separate the two, and
each is worth building into the generation system rather than checking only
afterward. 

These objectives also suggest what a reported kernel generation result should make
legible, along with the setup needed to interpret it.
\begin{itemize}[leftmargin=1.1em, itemsep=1pt, topsep=3pt, parsep=0pt]
  \item \textbf{Capability.} The baseline's provenance and how optimized it is,
  the SOL methodology used (peak reference and fusion assumptions), the
  attainment distribution across workloads beyond its mean, and the end-to-end
  impact beyond the per-kernel speedup.
  \item \textbf{Correctness.} The tolerance, precision, and accumulation mode
  accepted, and whether equivalence was checked beyond the benchmark's fixed
  inputs.
  \item \textbf{Coverage.} The shapes and input distributions evaluated, and
  performance off the tuned point.
  \item \textbf{Setup.} The device or devices, whether kernels were re-tuned per
  device or assumed to transfer, and the generation budget spent per kernel.
\end{itemize}
None of these are hard to report, yet leaving them out is
what lets a headline speedup stand in for progress that does not survive
real-world deployment.

\section{Conclusion}

Auto-KForge shows that agent-driven kernel generation can produce deployable
kernels across heterogeneous accelerators when the system is built around the
right objectives. Pairing hardware-in-the-loop verification with per-backend skill synthesis, shape-distribution optimization, and precision-contract
enforcement, we generated and deployed kernels on NVIDIA Blackwell and AMD MI350X,
including a PagedAttention kernel that raised end-to-end prefill throughput by
$35\%$. Capability against speed-of-light, correctness against the production contract, and coverage across the deployed shape distribution are what made this system work. All three belong inside the generation system, not only in the benchmarks that judge it.

\bibliographystyle{ACM-Reference-Format}
\bibliography{references}

\end{document}